\documentclass[preprint]{ptephy_v2}

\usepackage{hyperref}

\begin{document}

\title{
Compilation of $\Sigma$-Hyperon Production Cross Sections in the $(\pi, K^+)$ Reaction Measured with SKS at J-PARC
}


\author[1,2]{Mifuyu Ukai}
\affil{{High Energy Accelerator Research Organization (KEK),  Tsukuba, 305-0801, Japan}
\email{mifukai@post.kek.jp}}
\affil[2]{Department of Physics, Tohoku University, Sendai 980-8578, Japan}

\author[1]{Ryotaro Honda}

\author[2,3]{Yudai Ichikawa}
\affil[3]{Advanced Science Research Center, Japan Atomic Energy Agency, Tokai, Ibaraki 319-1195, Japan}

\author[4]{Manabu Moritsu}
\affil[4]{
Department of Electrical and Computer Engineering, National Institute of Technology, Akashi College, Akashi, Hyogo, 674-8501 Japan}

\author[1,5]{Kotaro Shirotori}
\affil[5]{Research Center for Nuclear Physics (RCNP), The University of Osaka, Osaka 567-0047, Japan}

\author[1]{Hitoshi Sugimura}

\author[5]{Tomonori Takahashi}

\author[1]{Toshiyuki Takahashi}

\author[3]{Takeshi O.~Yamamoto}




\begin{abstract}%
We present a compilation of $\Sigma$-hyperon production cross sections measured in the $(\pi,K^+)$ reaction,
 $\pi^+ p \rightarrow K^+ \Sigma^+$ and $\pi^- p \rightarrow K^+ \Sigma^-$, 
with Superconducting Kaon Spectrometer (SKS) at the J-PARC K1.8 beam line. 
The compilation is based on information available in refereed journal articles, doctoral theses, 
and original analysis records and numerical data files associated with these measurements.
It includes previously unpublished numerical datasets recovered from original analysis records, as well as CM-frame differential cross sections derived through point-by-point transformation of laboratory-frame data.

\end{abstract}

\subjectindex{$\Sigma$-hyperon production}

\maketitle

\section{Introduction}

$\Sigma$-hyperon production in the $(\pi,K^+)$ reaction provides important input for studies of strangeness-production mechanisms and serves as a valuable reference for hypernuclear and hadron physics experiments. 
Differential-cross-section data for the reactions $\pi^+ p \rightarrow K^+ \Sigma^+$ and $\pi^- p \rightarrow K^+ \Sigma^-$ have been used for studies of reaction mechanisms, comparisons with phenomenological models,  
and validation of experimental analysis procedures.

Earlier measurements of $\pi^+ p \rightarrow K^+ \Sigma^+$ and $\pi^- p \rightarrow K^+ \Sigma^-$ have been reported over a wide range of beam momenta \cite{ref1,ref2,ref3}. 

The $\Sigma$-production data presented in this work were obtained in a series of pion-beam experiments performed with  SKS at the J-PARC K1.8 beam line between 2010 and 2013,
namely   E19-1 \cite{E19_prl}, E19-2 \cite{E19_prc}, E27 \cite{E27_ptep_a,E27_ptep_b}, and E10 \cite{E10_prl,E10_prc}.
Although the primary objectives of these experiments were not dedicated studies of  $\Sigma$ production, 
the resulting datasets cover 
several beam momenta and  both charged-$\Sigma$ production channels. 
Information on the corresponding cross sections is available from refereed journal articles, doctoral theses, and unpublished numerical data preserved from the original analyses.
In many cases, graphical representations have been published without accompanying numerical tables. 
Published information on $\Sigma^-$ production remains limited in refereed journal publications.

The K1.8 beam line has subsequently continued to support a broad experimental program in hypernuclear spectroscopy 
and hadron physics with the KURAMA spectrometer~\cite{E07_A, E07_B, E07_C, E07_D, E42_A, E42_B}.
In particular, the same pion-induced strangeness-production technique was later employed 
in scattering experiments to investigate the $\Sigma^{+}p$ and $\Sigma^{-}p$ interactions~\cite{E40_A,E40_B,E40_C, E40_D}.


The present work compiles and documents the available $\Sigma$-production cross sections measured with SKS at the J-PARC K1.8 beam line. In addition to the published results, the compilation includes previously unpublished numerical data preserved in doctoral theses, analysis records, and original analysis frameworks, as well as previously unpublished 
CM-frame datasets derived from laboratory-frame measurements. 
Source-category labels are assigned to all datasets to document their origin and any processing applied during the 
compilation.

%
%


\section{Experimental setup and compiled datasets}

\subsection{Experimental setup}

The measurements included in this compilation were performed in the E19-1 (2010), E19-2 (2012), E27 (2012), and E10 (2012--2013) experiments using the J-PARC K1.8 beam line and SKS.

A primary proton beam extracted from the J-PARC 30-GeV proton synchrotron was directed onto the production target (T1).
%
The duration of beam extraction cycle was 6.0 s and the beam spill lasted typically 2.0 s.
These timing conditions were common for all measurements included in the present compilation.

The K1.8 beam line is a separated secondary-particle beam line that delivers charged-particle  beams with
momenta up to 2 GeV/$c$ \cite{K18BL}.
The beam line is equipped with a two-stage electrostatic separator system  to provide high-purity kaon beams.
For all measurements included in this compilation, the beam momentum bite was set to 1\% (r.m.s.) using the same momentum-slit opening width.

The momenta of incident pions were analyzed using the K1.8 beam-line spectrometer,
achieving a momentum resolution of approximately $10^{-3}$ (FWHM).

Scattered kaons were identified and momentum-analyzed using the SKS system, 
which provides a momentum resolution of $2 \times 10^{-3}$ (FWHM) and an acceptance of approximately 100 msr
\cite{SKS}.

Between the E19-1 and E19-2 runs, the SKS geometry  was adjusted in preparation for subsequent
experiments at the K1.8 beam line, such as  E13 \cite{E13_a, E13_b} and E05 \cite{E05_a, E05_b}. 
The bending angle of the central  trajectory was changed from $100^\circ$ to $85^\circ$.


Between E27 and E10, part of the beam-line tracking system was upgraded to improve 
the rate capability required for the higher-intensity pion beam used in E10 \cite{BFT}.


The experimental targets for the $\Sigma$ production measurements were liquid hydrogen (LH$_2$) in E19-1, E19-2, and E27, and polyethylene (CH$_2$) in E10.

\subsection{Data summary}

The datasets included in the present compilation are summarized in Table~\ref{tab_data_summary}. 
The compiled measurements comprise the reactions $\pi^+ p \rightarrow K^+ \Sigma^+$ and $\pi^- p \rightarrow K^+ \Sigma^-$ obtained in the E19-1, E19-2, E27, and E10 experiments.
%
For the $\pi^+ p \rightarrow K^+ \Sigma^+$ reaction, the compiled datasets include measurements obtained at beam momenta around 1.4 GeV/$c$, as well as at 1.58 and 1.69 GeV/$c$.
For the $\pi^- p \rightarrow K^+ \Sigma^-$ reaction, the available datasets include measurements at beam momenta around 1.4 GeV/$c$ and at 1.46 GeV/$c$.


\begin{table}[!h]
\caption{Summary of the compiled $\Sigma$-production datasets.
}

\label{tab_data_summary}
\centering
\begin{tabular}{lllll}
\hline
Exp\# & $p_\pi$ &Total incident pions &Beam intensity \\ 
         &(GeV/$c$) &              & ($\times 10^6$/spill) & \\ 
\hline
\hline
Reaction & \multicolumn{2}{c}{$\pi ^+ p \to K^+ \Sigma ^+$}\\
\hline
E19-1 & 1.37 &$2.9 \times 10^9 $&1.0 \\
E19-2 & 1.38 &$8.5 \times 10^8 $&0.5 \\
E27    & 1.58 &$1.2 \times 10^9 $&3.0 \\
E27    & 1.69 &$7.6 \times 10^9 $&3.0 \\
E10    & 1.39 &$2.5 \times 10^9 $&3.5 \\
\hline
\hline
Reaction & \multicolumn{2}{c}{$\pi ^- p \to K^+ \Sigma ^-$}\\
\hline
E19-1 &1.38  &$1.2 \times 10^{10}$&1.0 \\
E19-2 &1.38  &$3.8 \times 10^9$   &1.4    \\
E19-2 &1.46  &$8.7 \times 10^9$   &1.7\\
E10    &1.39  &$2.4 \times 10^{10}$&10 \\
\hline
\end{tabular}
\end{table}

\section{Data compilation procedure}

The differential cross sections compiled in this work were obtained from analyses of missing-mass spectra measured in the $(\pi,K^+)$ reaction. 
In the original analyses, $\Sigma$ production yields were extracted from these spectra and converted into differential cross sections after applying the necessary acceptance, efficiency, and normalization corrections.
 Details of the original analyses can be found in Refs.~\cite{E19_prl,E19_prc,E27_ptep_a,E27_ptep_b,E10_prl,E10_prc}.

\subsection{Source data and validation}

The datasets included in this compilation originate from several sources, 
including published journal articles, doctoral theses, 
and previously unpublished numerical data preserved from the original analyses. 
The compilation also includes previously unpublished CM-frame datasets derived from laboratory-frame data.

%
%


\subsection{Transformation to the center-of-mass frame}
\label{cm_trans}

For the E19-1 and E27 datasets, differential cross sections were additionally expressed in the center-of-mass (CM) frame. The CM-frame quantities were obtained through a point-by-point transformation of the laboratory-frame measurements using the corresponding kinematic Jacobian factors.
%
No interpolation or fitting procedure was applied during the transformation.

\subsection{Data-source classification} 

The source categories used in this compilation are summarized in Table~\ref{tab_code}.

Some compiled datasets are associated with multiple source categories. 
In such cases, the assigned labels document both the origin of the numerical values and any subsequent processing performed during the compilation procedure.

The source categories defined in this work provide a concise record of the origin of each dataset and any processing applied during the compilation.

\begin{table}[!h]
\caption{Definition of  source categories used in this compilation.
}

\label{tab_code}
\centering
\begin{tabular}{lp{0.7\linewidth}}
\hline
Source category & Description \\
J                & Numerical data published in a refereed journal article  \\
D                & Numerical data published in a doctoral thesis  \\
O                & Previously unpublished numerical data preserved from the original analyses
                      and presented here for the first time\\
C                & Previously unpublished CM-frame data derived  through a point-by-point transformation of laboratory-frame data \\
\hline
\end{tabular}
\end{table}

\section{Compiled differential cross sections}

The differential cross sections compiled in this work are presented 
in Tables~\ref{tab_sigma_p_lab_a}--\ref{tab_sigma_m_cm}
for the 
$\pi^+ p \rightarrow K^+ \Sigma^+$ and $\pi^- p \rightarrow K^+ \Sigma^-$  reactions.
Both statistical and systematic uncertainties are included when reported in the original source. 
For datasets without published systematic uncertainties, only statistical uncertainties are listed.

All datasets are accompanied by source-category labels shown in Table \ref{tab_code}. 
These labels identify the source of the 
numerical values and any processing applied during the compilation procedure.
CM-frame cross sections are included for datasets for which laboratory-frame numerical values were available.

\subsection{$\pi^+ p \rightarrow K^+ \Sigma^+$}

\begin{figure}[!h]
\centering\includegraphics[width=15.5cm]{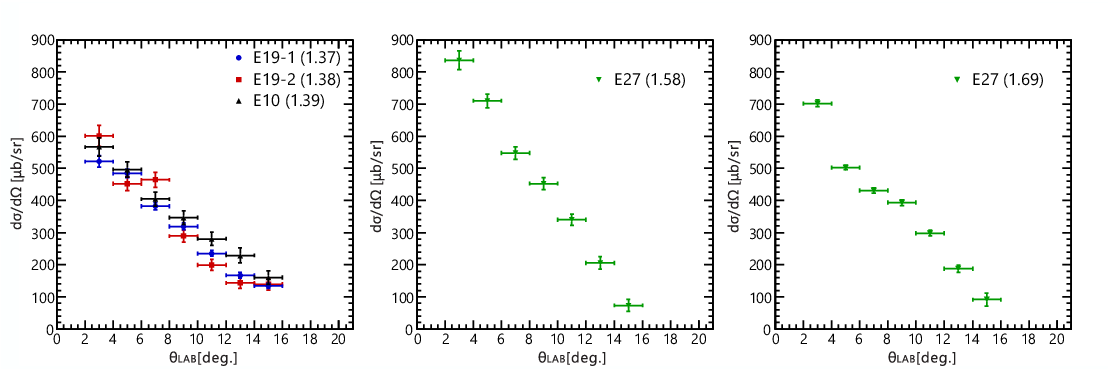}
\caption{
Laboratory-frame differential cross sections for the $\pi^+ p \rightarrow K^+ \Sigma^+$ reaction.
(a) E19-1 \cite{E19_prl}, E19-2 \cite{E19_prc, moritsu_D}, and E10 \cite{E10_prc} data obtained at beam momenta around 1.4 GeV/$c$. 
(b) E27 data at 1.58 GeV/$c$ \cite{ichikawa_D}.
(c) E27 data at 1.69 GeV/$c$ \cite{E27_ptep_a}. The error bars represent statistical uncertainties only. 
} 
\label{fig_sigma_p_lab}
\end{figure}

\begin{figure}[!h]
\centering\includegraphics[width=15.5cm]{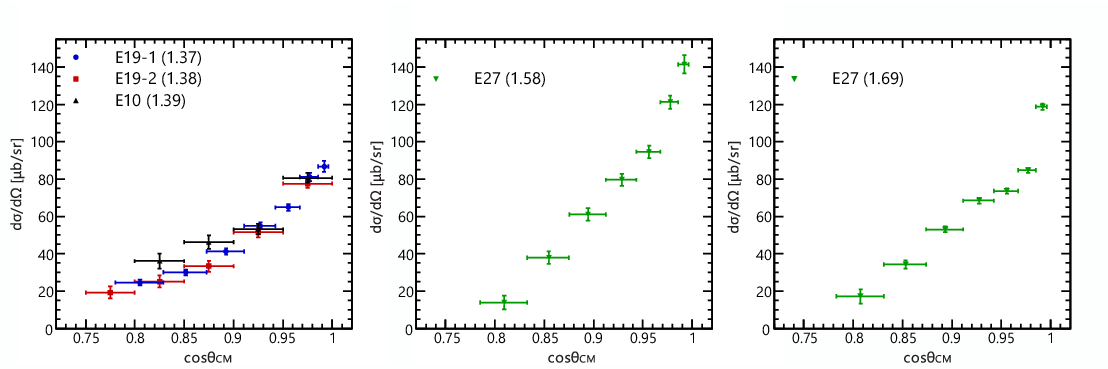}
\caption{
CM-frame differential cross sections for the $\pi^+ p \rightarrow K^+ \Sigma^+$ reaction. 
(a) E19-1 (derived from Ref.~\cite{E19_prl}), E19-2  \cite{E19_prc, moritsu_D}, and E10 \cite{E10_prc} data obtained at beam momenta around 1.4 GeV/$c$. 
(b) E27 data at 1.58 GeV/$c$ (derived from Ref.~\cite{ichikawa_D}). 
(c) E27 data at 1.69 GeV/$c$ (derived from Ref.~\cite{E27_ptep_a}). 
The error bars represent statistical uncertainties only. 
%
}
\label{fig_sigma_p_cm}
\end{figure}

The compiled laboratory-frame and CM-frame
differential cross sections for the $\pi^+ p \rightarrow K^+ \Sigma^+$ reaction are shown 
in Figs.~\ref{fig_sigma_p_lab} and \ref{fig_sigma_p_cm}, respectively. 
The corresponding numerical values are listed in 
Tables~\ref{tab_sigma_p_lab_a}--\ref{tab_sigma_p_cm_b}.

\begin{table}[!h]
\caption{Laboratory-frame differential cross sections for $\pi^+ p \to K^+ \Sigma ^+$
measured at beam momenta around 1.4 GeV/c.
}

\label{tab_sigma_p_lab_a}
\centering
\begin{tabular}{lccccl}
\hline         
\hline
$\theta_{Lab.}$ & $d\sigma /d_\Omega $ &  \multicolumn{2}{c}{Errors}      & Source category & Ref.\\
(deg.)              &($\mu$b/sr)                &            Stat.    & Syst.     \\
                      &                                   &   ($\mu$b/sr)                     & ($\mu$b/sr)            &            & \\
\hline
E19-1 & \multicolumn{3}{c}{$p_\pi$ = 1.37 GeV/$c$} &   O  & \cite{E19_prl}\\
~3$^\circ$ &520.9&18.0& --\\
~5$^\circ$ &483.4&12.9& --\\
~7$^\circ$ &381.6&11.3& -- \\
~9$^\circ$ &318.7&10.5& --\\
11$^\circ$ &234.7&~9.0& -- \\
13$^\circ$ &167.1&~8.5& -- \\
15$^\circ$ &133.3&~8.1& --\\
\hline
E19-2 & \multicolumn{3}{c}{$p_\pi$ = 1.38 GeV/$c$} &   D   &  \cite{E19_prc, moritsu_D}\\
~3$^\circ$ &      601  & 32  &  --\\
~5$^\circ$ &      452  & 22  &  -- \\
~7$^\circ$ &      464  & 23  &  -- \\
~9$^\circ$ &      289 & 19   & -- \\
11$^\circ$ &    199  &17    &--\\
13$^\circ$ &    143  &17    & --\\
15$^\circ$ &    139  &18    & --\\
\hline
E10 & \multicolumn{3}{c}{$p_\pi$ = 1.39 GeV/$c$}  &  J   & \cite{E10_prc} \\
~3$^\circ$ &  566.2 &28.5 & 28.9\\ 
~5$^\circ$ &  496.1 &23.3 & 21.8\\
~7$^\circ$ &  404.1 &22.0 & 19.4\\
~9$^\circ$ &  346.1 &21.1 & 15.6\\
11$^\circ$& 280.3 &20.6 & 20.2\\
13$^\circ$& 228.6 &23.9 & 18.5\\
15$^\circ$& 159.9 &21.6 & 18.6\\
\hline
\hline
\end{tabular}
\end{table}

\begin{table}[!h]
\caption{Laboratory-frame differential cross sections for $\pi^+ p \to K^+ \Sigma ^+$
measured at beam momenta of 1.58 and 1.69 GeV/$c$.
}

\label{tab_sigma_p_lab_b}
\centering
\begin{tabular}{lccccl}
\hline         
\hline
$\theta_{Lab.}$ & $d\sigma /d_\Omega $ &  \multicolumn{2}{c}{Errors}      & Source category & Ref.\\
(deg.)            &($\mu$b/sr)                &            Stat.    & Syst.     \\
                      &                                   &   ($\mu$b/sr)                     & ($\mu$b/sr)            &            & \\
\hline
E27 & \multicolumn{3}{c}{$p_\pi$ = 1.58 GeV/$c$} &   O  & \cite{ichikawa_D}\\
~3$^\circ$  &  835.6 & 28.9 & --\\
~5$^\circ$  &  710.0 & 20.9 & --\\
~7$^\circ$  &  547.2 & 19.3 & --\\
~9$^\circ$  &  452.4 & 18.5 & -- \\
11$^\circ$ & 339.5 & 18.2 & --\\
13$^\circ$ & 205.2 & 18.7 & --\\
15$^\circ$ &  ~~73.0& 19.1 & --\\
\hline
E27 & \multicolumn{3}{c}{$p_\pi$ = 1.69 GeV/$c$} &   O   &  \cite{E27_ptep_a}\\
~3$^\circ$ &      701.7  & 10.6  &  --\\
~5$^\circ$ &      502.2  & ~7.4  &  -- \\
~7$^\circ$ &      430.6  & ~8.4  &  -- \\
~9$^\circ$ &      393.1 & ~9.0   &  -- \\
11$^\circ$ &    297.9  &~9.2    &   --\\
13$^\circ$ &    187.0  &11.7    &   --\\
15$^\circ$ &    ~91.1  &20.0    &   --\\
\hline
\hline
\end{tabular}
\end{table}

\begin{table}[!h]
\caption{CM-frame differential cross sections for $\pi^+ p \to K^+ \Sigma^+$
measured at beam momenta around 1.4 GeV/c.
}

\label{tab_sigma_p_cm_a}
\centering
\begin{tabular}{lccccl}
\hline         
\hline
$\cos \theta_{CM}$ & $d\sigma /d_\Omega $ &  \multicolumn{2}{c}{Errors}      & Source category & Ref.\\
             &($\mu$b/sr)                &            Stat.    & Syst.     \\
                      &                                   &   ($\mu$b/sr)                     & ($\mu$b/sr)            &            & \\
\hline
E19-1 & \multicolumn{3}{c}{$p_\pi$ = 1.37 GeV/$c$} &   O, C  & \cite{E19_prl}\\
0.9918& 	86.80& 	3.00& -- \\
0.9772& 	81.17& 	2.17& -- \\
0.9556& 	64.81& 	1.92& -- \\
0.9272& 	54.96& 	1.82& -- \\
0.8924& 	41.24& 	1.58& -- \\ 
0.8516& 	30.02& 	1.53& -- \\
0.8052& 	24.57& 	1.49& -- \\

\hline

E19-2 & \multicolumn{3}{c}{$p_\pi$ = 1.38 GeV/$c$} &   D   &  \cite{E19_prc, moritsu_D}\\
0.975&      77.6  & 2.4  &  --\\
0.925&      51.4  & 2.6  &  -- \\
0.875&      33.3  & 2.9  &  -- \\
0.825&      25.1  & 3.2  &  -- \\
0.775&      19.2  & 3.2  &  --\\

\hline
E10 & \multicolumn{3}{c}{$p_\pi$ = 1.39 GeV/$c$}  &  J   & \cite{E10_prc} \\
0.975 &  80.69 &2.55 & 3.55\\ 
0.925 &  53.10 &2.81 & 2.39\\
0.875 &  46.23 &3.59 & 3.51\\
0.825 &  36.06 &4.01 & 3.00\\
\hline
\hline
\end{tabular}

\end{table}

\begin{table}[!h]
\caption{CM-frame differential cross sections for $\pi^+ p \to K^+ \Sigma ^+$
measured at beam momenta of 1.58 and 1.69 GeV/$c$.
}

\label{tab_sigma_p_cm_b}
\centering
\begin{tabular}{lccccl}
\hline         
\hline
$\cos \theta_{CM}$ & $d\sigma /d_\Omega $ &  \multicolumn{2}{c}{Errors}      & Source category & Ref.\\
             &($\mu$b/sr)                &         Stat.    & Syst.     \\
                      &                                   &   ($\mu$b/sr)                     & ($\mu$b/sr)            &            & \\
\hline
E27 & \multicolumn{3}{c}{$p_\pi$ = 1.58 GeV/$c$} &   O, C  & \cite{ichikawa_D}\\
0.9919&  141.5 & 4.9 & --\\
0.9776&  121.3 & 3.6 & --\\
0.9563&  ~94.7 & 3.3 & --\\
0.9285&  ~79.6 & 3.3 & -- \\
0.8944&  ~61.0 & 3.3 & --\\
0.8546&  ~37.8 & 3.4 & --\\
0.8094&  ~13.8 & 3.6 & --\\
\hline
E27 & \multicolumn{3}{c}{$p_\pi$ = 1.69 GeV/$c$} &   O, C   &  \cite{E27_ptep_a}\\
0.9918&  118.8 & 1.8 & --\\
0.9773&  ~84.7 & 1.2 & --\\
0.9558&  ~73.6 & 1.4 & --\\
0.9276&  ~68.4 & 1.6 & -- \\
0.8932&  ~53.0 & 1.6 & --\\
0.8530&  ~34.2 & 2.1 & --\\
0.8075&  ~17.2 & 3.8 & --\\
\hline
\hline
\end{tabular}
\end{table}

\subsection{$\pi^- p \rightarrow K^+ \Sigma^-$}

\begin{figure}[!h]
\centering\includegraphics[width=15.5cm]{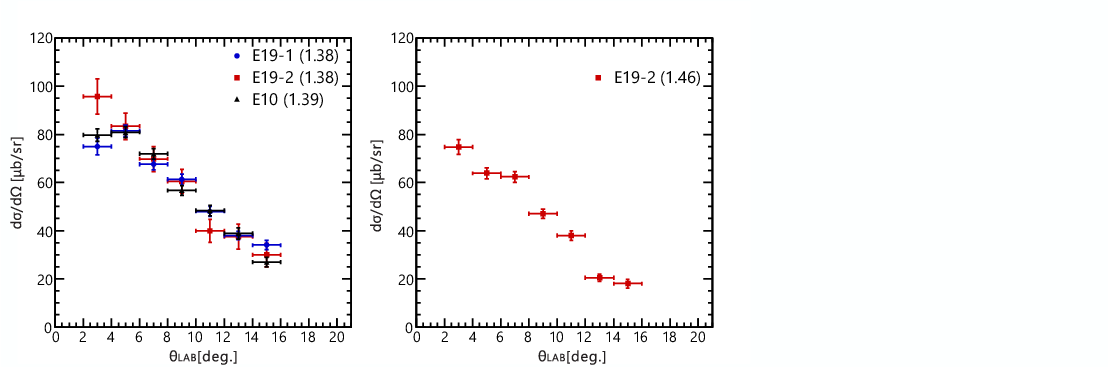}
\caption{
Laboratory-frame differential cross sections for the $\pi^- p \rightarrow K^+ \Sigma^-$ reaction.
(a) E19-1 \cite{tori_D}, E19-2 \cite{moritsu_D}, and E10 \cite{E10_prc} data obtained at beam momenta around 1.4 GeV/$c$. 
(b) E19-2 data at beam momentum of 1.46 GeV/$c$ \cite{moritsu_D}.
The error bars represent statistical uncertainties only. 
}
\label{fig_sigma_m_lab}
\end{figure}

\begin{figure}[!h]
\centering\includegraphics[width=15.5cm]{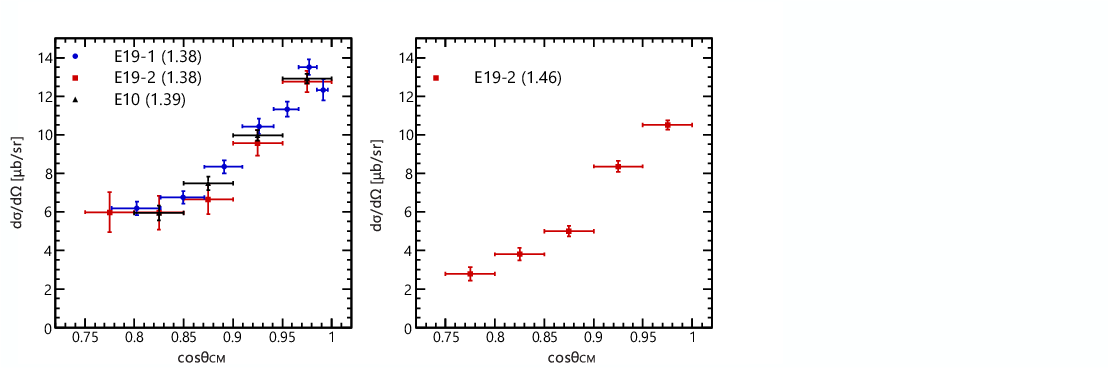}
\caption{
CM-frame differential cross sections for the $\pi^- p \rightarrow K^+ \Sigma^-$ reaction.
(a) E19-1 (derived from Ref.~\cite{tori_D}), E19-2 \cite{moritsu_D}, and E10 \cite{E10_prc} data obtained at beam momenta around 1.4 GeV/$c$. 
(b) E19-2 data at beam momentum of 1.46 GeV/$c$ \cite{moritsu_D}.
The error bars represent statistical uncertainties only. 
%
%
%
}
\label{fig_sigma_m_cm}
\end{figure}

The compiled laboratory-frame and CM-frame
differential cross sections for the $\pi^- p \rightarrow K^+ \Sigma^-$ reaction are shown 
in Figs.~\ref{fig_sigma_m_lab} and \ref{fig_sigma_m_cm}, respectively. 
The corresponding numerical values are listed in 
Tables~\ref{tab_sigma_m_lab}--\ref{tab_sigma_m_cm}.

\begin{table}[!h]
\caption{Laboratory-frame differential cross sections for $\pi^- p \to K^+ \Sigma^-$
measured at beam momenta around 1.4 GeV/c and 1.46 GeV/$c$.
}

\label{tab_sigma_m_lab}
\centering
\begin{tabular}{lccccl}
\hline         
\hline
$\theta_{Lab.}$ & $d\sigma /d_\Omega $ &  \multicolumn{2}{c}{Errors}      & Source category & Ref.\\
(deg.)              &($\mu$b/sr)                 &            Stat.    & Syst.     \\
                      &                                   &   ($\mu$b/sr)                     & ($\mu$b/sr)            &            & \\
\hline
E19-1 & \multicolumn{3}{c}{$p_\pi$ = 1.38 GeV/$c$} &   O  & \cite{tori_D}\\
~3$^\circ$ &74.92 &3.43&--\\
~5$^\circ$ &81.46 &2.40&--\\
~7$^\circ$ &67.52 &2.29&--\\
~9$^\circ$ &61.27 &2.24&--\\
11$^\circ$ &48.00 &1.98&--\\
13$^\circ$ &37.99 &1.79&--\\
15$^\circ$ &33.98 &1.92&--\\
\hline

E19-2 & \multicolumn{3}{c}{$p_\pi$ = 1.38 GeV/$c$} &   D   &  \cite{moritsu_D}\\
~3$^\circ$ &      95.7  & 7.4  &  --\\
~5$^\circ$ &      83.3  & 5.5  &  -- \\
~7$^\circ$ &      69.8  & 5.2  &  -- \\
~9$^\circ$ &      60.4  & 5.0  & -- \\
11$^\circ$ &      39.9  & 4.8  &--\\
13$^\circ$ &      37.5  & 5.2  & --\\
15$^\circ$ &      29.9  & 4.9  & --\\

\hline
E10 & \multicolumn{3}{c}{$p_\pi$ = 1.39 GeV/$c$}  &  J   & \cite{E10_prc} \\
~3$^\circ$ &  79.66 &2.63 & 9.40\\ 
~5$^\circ$ &  80.85 &2.25 & 9.22\\
~7$^\circ$ &  71.91 &2.25 & 8.34\\
~9$^\circ$ &  56.66 &2.03 & 6.46\\
11$^\circ$&   48.34 &2.10 & 5.51\\
13$^\circ$&   38.83 &2.31 & 4.54\\
15$^\circ$&   26.95 &2.02 & 3.13\\

\hline
E19-2 & \multicolumn{3}{c}{$p_\pi$ = 1.46 GeV/$c$} &   D  & \cite{moritsu_D}\\
~3$^\circ$ &  74.7 & 3.1 & --\\
~5$^\circ$ &  63.8 & 2.2 & --\\
~7$^\circ$ &  62.3 & 2.3 & --\\
~9$^\circ$ &  47.0 & 2.0 & -- \\
11$^\circ$ & 38.0  & 1.9 & -- \\
13$^\circ$ & 20.4  & 1.5 & -- \\
15$^\circ$ & 18.0  & 1.8 & -- \\
\hline
\hline
\end{tabular}
\end{table}

\begin{table}[!h]
\caption{CM-frame differential cross sections for $\pi^- p \to K^+ \Sigma^-$
measured at beam momenta around 1.4 GeV/$c$ and 1.46 GeV/$c$.
}

\label{tab_sigma_m_cm}
\centering
\begin{tabular}{lccccl}
\hline         
\hline
$\cos \theta_{CM}$ & $d\sigma /d_\Omega $ &  \multicolumn{2}{c}{Errors}      & Source category & Ref.\\
            &($\mu$b/sr)              &            Stat.    & Syst.     \\
                      &                                   &   ($\mu$b/sr)                     & ($\mu$b/sr)            &            & \\
\hline
E19-1 & \multicolumn{3}{c}{$p_\pi$ = 1.38 GeV/$c$} &   O, C  & \cite{tori_D}\\
0.9917 	&	12.32 	&	0.56 	&--\\
0.9769 	&	13.50 	&	0.40 	&--\\
0.9550 	&	11.32 	&	0.38 	&--\\
0.9263 	&	10.43 	&	0.38 	&--\\
0.8910 	&	8.33 	&	0.34 	&--\\
0.8496 	&	6.74 	&	0.32 	&--\\
0.8027 	&	6.19 	&	0.35 	&--\\

\hline

E19-2 & \multicolumn{3}{c}{$p_\pi$ = 1.38 GeV/$c$} &   D   &  \cite{moritsu_D}\\
0.975&      12.75  & 0.56  &  --\\
0.925&      ~9.56  & 0.66  &  -- \\
0.875&      ~6.64  & 0.77  &  -- \\
0.825&      ~5.95  & 0.88  & -- \\
0.775&      ~5.97  & 1.05  &--\\

\hline
E10 & \multicolumn{3}{c}{$p_\pi$ = 1.39 GeV/$c$}  &  J   & \cite{E10_prc} \\
0.975&  12.91 &0.25 & 1.72\\ 
0.925&  ~9.96 &0.28 & 1.40\\
0.875&  ~7.47 &0.35 & 1.20\\
0.825&  ~5.94 &0.38 & 1.06\\

\hline
E19-2 & \multicolumn{3}{c}{$p_\pi$ = 1.46 GeV/$c$} &   D  & \cite{moritsu_D}\\
0.975 &  10.50 & 0.24 & --\\
0.925 &  8.35  &  0.29 & --\\
0.875 &  4.98  &  0.27 & --\\
0.825 &  3.79  &  0.32 & -- \\
0.775 &  2.77  &  0.35 & -- \\
\hline
\hline
\end{tabular}
\end{table}

\section{Summary} 

We have presented a compilation of elementary $\Sigma$-hyperon production cross sections measured in the $(\pi,K^+)$ reaction with SKS at the J-PARC K1.8 beam line. The compilation includes data obtained in the E19-1, E19-2, E27, and E10 experiments and covers the reactions $\pi^+ p \rightarrow K^+ \Sigma^+$ and $\pi^- p \rightarrow K^+ \Sigma^-$. Laboratory-frame and CM-frame differential cross sections are compiled and presented together with source-category information describing the origin of the numerical values and any processing applied during the compilation. The compilation also includes previously unpublished numerical datasets recovered from original analysis records, as well as CM-frame datasets derived through point-by-point transformation of the corresponding laboratory-frame data.
The compiled datasets provide a consolidated and accessible reference for $\Sigma$ production measurements performed with SKS.

\section*{Acknowledgment}

The authors thank the members of the J-PARC E19, E27, and E10 collaborations for their contributions to the measurements and analyses from which the datasets compiled in this work were obtained.
The work was supported by JSPS KAKENHI Grant Numbers 25H01272.


%

\end{document}